\pdfoutput=1
\documentclass[11pt,a4paper]{article}
\usepackage[utf8]{inputenc}
\usepackage[T1]{fontenc}
\usepackage{lmodern}
\usepackage[margin=2.5cm]{geometry}
\usepackage{amsmath}
\usepackage{graphicx}
\usepackage{booktabs}
\usepackage{longtable}
\usepackage{array}
\usepackage{xcolor}
\usepackage[numbers,sort&compress]{natbib}
\usepackage{authblk}
\usepackage[colorlinks=true,linkcolor=blue!50!black,citecolor=blue!50!black,urlcolor=blue!50!black]{hyperref}

\newcommand{\code}[1]{\texttt{#1}}

\newcolumntype{L}[1]{>{\raggedright\arraybackslash}p{#1}}

\title{MAGMATOMIX/UMD: a parallel package for the analysis of molecular-dynamics simulations of melts and fluids}

\author[1,2]{Razvan Caracas\thanks{Corresponding author: caracas@ipgp.fr}}
\author[1]{Kevin Jiguet-Covex}
\author[1]{Mathilde Andronaco}
\author[3]{Ana Anzulovic}
\author[1]{Tim F. G. Bögels}
\author[3]{Anne H. Davis}
\author[3]{Ozge Ozgurel}
\author[1]{Adrien Saurety}
\author[4]{Emma Stoutenburg}
\author[1]{Xi Zhu}
\affil[1]{Institut de Physique du Globe de Paris, Universit\'e Paris Cit\'e, CNRS, Paris, France}
\affil[2]{The Research Institute of the University of Bucharest (ICUB), University of Bucharest, Bucharest, Romania}
\affil[3]{Center for Planetary Habitability (PHAB), University of Oslo, Oslo, Norway}
\affil[4]{Department of the Geophysical Sciences, University of Chicago, Chicago, IL, USA}
\date{December 21, 2026}

\begin{document}
\maketitle

\begin{abstract}
Molecular-dynamics simulations of melts and fluids contain a wealth of information, but its reliable extraction requires dedicated tools. Here, we present version 3 of MAGMATOMIX/UMD, an open-source Python package for the post-processing of ab initio and classical molecular-dynamics simulations, which updates the package presented in 2021. It is built around a simple text format, the UMD file, which stores the trajectory and the thermodynamic conditions of a run, independently of the code that produced it. We now read the outputs of VASP (including on-the-fly machine-learning runs), ABINIT, CASTEP, CP2K, and LAMMPS. We add analyses of molecular orientations, rotational dynamics and entropy, compositional fluctuations, and the exchange of atoms between a melt and its gas (at the gas pressure) or between two condensed phases, such as liquid iron and a silicate melt. Every analysis works in cells of any shape and in NPT runs. All the statistical results come with errors that we calibrate on synthetic data: averages, heat capacities, diffusion coefficients and the diffusion tensor, viscosities, vibrational densities of states, harmonic and two-phase thermodynamics, and free energies from thermodynamic integration. An automated workflow runs the whole analysis and checks the quality of each run. A validation suite runs the scripts on reference simulations and on synthetic trajectories with exact answers. We process the snapshots in parallel, in batches sized from their bytes, which makes the whole analysis of a typical ab initio run six times faster than in version 2.12. Finally, we outline the path toward systems of up to a billion atoms.
\end{abstract}

\section{Introduction}

Melts and fluids control much of the chemical exchange and mass transport in natural environments~\cite{caracas_analyzing_2021}. But their properties, such as density, diffusion, and viscosity, are difficult to measure: melts require high temperatures and are hard to quench. Consequently, molecular-dynamics (MD) simulations are today a major tool to study them. Such simulations contain a wealth of information on the structure, the transport, and the thermodynamics of melts and supercritical fluids. But extracting it reliably takes more than computing a pair-distribution function. Visualization and analysis tools, like OVITO~\cite{stukowski_visualization_2010}, VMD~\cite{humphrey_vmd_1996}, TRAVIS~\cite{brehm_travis_2011,brehm_travisfree_2020}, or MDAnalysis~\cite{michaud-agrawal_mdanalysis_2011}, cover much of the structural analysis. However, the chemistry of the fluid (speciation, bond lifetimes, polymerization), as well as its transport and thermodynamic properties with meaningful error bars, are usually left to scripts written by each group.

We wrote the UMD package~\cite{caracas_analyzing_2021} for this purpose: to analyze the chemistry of silicate and oxide melts, of water-rich fluids, and of vapor. Its central idea is a code-independent text file (\code{.umd.dat}) that holds the trajectory and the thermodynamic conditions of a run; parsers write it from the outputs of various MD codes, and every analysis reads it. The 2021 paper~\cite{caracas_analyzing_2021} describes the package as a step-by-step protocol.

The package has been used by our group and by others on various melts and fluids, simulated by both ab initio and classical MD. Table~\ref{tab:applications} lists a series of examples. They cover the local atomic structure and coordination, the speciation of volatiles and their exchange with a vapor, free energies and entropies from thermodynamic integration, and transport properties.

\begin{table}[!htbp]
\centering\small
\caption{Examples of published studies that used the Magmatomix/UMD package. The previous versions gave no error bars; the effects measured on our test runs (Section~\ref{sec:corrections}) show how far such results may change.}
\label{tab:applications}
\begin{tabular}{L{5.4cm}L{7.0cm}L{1.3cm}}
\toprule
System & Analyses with MAGMATOMIX/UMD & Ref. \\
\midrule
Pyrolite melt, magma-ocean equation of state & Si-O pair distributions and coordination; viscosity & \cite{caracas_thermal_2024} \\
Pyrolite melt with He and CO$_2$, with nanobubbles & Bonds, speciation, vapor species as small clusters; partition of He & \cite{davis_degassing_2024} \\
Methane-bearing pyrolite melt & Persistence of CH$_4$, carbon speciation, exchange with the vapor & \cite{davis_dissociation_2026} \\
Chondrule, chondrite-matrix and pyrolite melts along shock Hugoniots & Hugoniot equations of state; entropy by thermodynamic integration, threshold of vapor formation & \cite{saurety_impactinduced_2025} \\
Hydrous chondrule melt under shock & Pair distributions, mean square displacements & \cite{saurety_hydrous_2025} \\
Carbonated chondrule melt under shock & Carbon speciation with a minimum lifetime of one vibration & \cite{saurety_carbonated_2026} \\
Liquid Fe-H alloys at 10-136~GPa & Free energy, entropy and Gibbs energy of mixing by thermodynamic integration; bonds from the pair distributions, polymerization, exsolved hydrogen & \cite{stoutenburg_immiscibility_2026} \\
MgSiO$_3$ liquid up to terapascal pressures & Pair distributions, coordination, bond lengths & \cite{luo_thermophysical_2025} \\
Fluorinated granitic melt, classical force field (LAMMPS) & Mean square displacements, viscosity, vibrational density of states, bonds and lifetimes of Fluorine & \cite{wilner_fluorinated_2026} \\
\bottomrule
\end{tabular}
\end{table}

With version 3, the package takes the name MAGMATOMIX, to make it unique and easy to find; UMD remains the name of its file format and of its scripts, and, for the time being, we adopt the name MAGMATOMIX/UMD for the package. Since 2021, we have rewritten the package script by script. Our aims are to make every analysis correct in any simulation cell, including non-orthogonal and variable cells, to give every statistical quantity a calibrated error, to automate the analysis, to check it in a systematic manner, and to make it fast. Releases 2.7 to 2.14 (October-November 2026) did this, and led to the stable version 3.0. Releases 3.0.1 to 3.5.10 (November-December 2026) added CP2K, CASTEP, and ABINIT parsers. Further implemented properties are the orientations of molecular units, compositional fluctuations, the exchange of atoms between phases, and the relative displacements of bonds. We also added native Windows support.

Here, we describe the package as it is now, in version 3.5.10 (Sections~\ref{sec:format}-\ref{sec:methods}). Then we show how we validate it (Section~\ref{sec:validation}) and how we parallelize it (Section~\ref{sec:performance}). We summarize the errors of former versions that we found along the way (Section~\ref{sec:corrections}), and we show an example on a pyrolite melt (Section~\ref{sec:example}). Finally, we outline the next versions (Section~\ref{sec:outlook}).

\section{The UMD file and the parsers}\label{sec:format}

A UMD file is plain text. It starts with a header that describes the composition of the cell: the number of atoms, the elements, their masses and valence electrons, and the type of every atom. Then each snapshot is detailed in one block. The block has one line per scalar or tensor quantity (time, energies, temperature, pressure, stress tensor, cell vectors), followed by one line per atom (reduced, Cartesian, and unwrapped Cartesian positions, velocities, forces, and optionally charges and magnetic moments). The line of each quantity begins with a keyword. In this way, new information can be added without changing the old lines.

Several formats already exist for the trajectories, but each of them holds only part of what the analyses need. XYZ and its extended version store positions and, optionally, forces and a few labels per frame, with no agreed fields or units for the thermodynamics. DCD and XTC store only positions. The LAMMPS dumps have no energies or stresses, which are written in a separate log. Self-describing binary containers, like H5MD~\cite{debuyl_h5md_2014}, can hold everything, but they need a library to be read, and they leave the choice of quantities, units, and sign conventions to each code.

Each analysis of MAGMATOMIX/UMD uses, for every snapshot, the complete set or a subset of the following quantities: the cell, the positions, the velocities, the forces, the energies, the temperature, and the full stress tensor. The viscosity is obtained from the stresses, the vibrational spectra from the velocities, the heat capacity from the energies, and the mean square displacements from the unwrapped positions. A UMD file stores the full set in fixed units (\AA, fs, eV, GPa) and with fixed conventions; for example, the stress is positive in compression and includes the kinetic part. These choices are made once, in the parser, which still has access to every MD step of the run. This is essential for the unwrapping, which needs every step and cannot be redone reliably from frames written every few steps. As such, the analysis scripts do not depend on the code that ran the simulation.

Plain text can be read by eye, by \code{grep}, or by a few lines of any language. It compresses well, and it will still be readable decades from now. The units are written in the file, next to the values or in the line that precedes the list of atoms, so a single snapshot can be read without the code or a separate description. The units and the keywords take less than 0.5\,\% of the size of a file of 100 atoms, and their share decreases as the system grows. The package still works with the other formats: \code{umd2out.py} writes extended XYZ, POSCAR, LAMMPS, and DeepMD files.

With version 3.0 we add a rule: \emph{no update may change the format in a way that breaks the reading of UMD files by the current or by any former version of the package}. Plain text makes this rule easy to keep, as new information goes into new lines that every reader skips. For example, the header now ends with a line that states the code that produced the run (\code{origin VASP : \ldots}), and the bonding files record the first snapshot used. We checked and validated the readers of former versions on the new files.

The runs can be kept compressed (\code{.umd.dat.gz}). Every script decompresses the file into a temporary folder, reads it there, and writes its outputs under the usual names next to the compressed file. The temporary file is removed at the end, also after an error. The outputs are identical to those obtained from the uncompressed file. A binary file type is planned for very large systems (Section~\ref{sec:outlook}).

We provide parsers that convert the outputs of a series of MD codes:
\begin{itemize}
\item \code{VaspParser.py} reads the OUTCAR files of VASP~\cite{kresse_ab_1993}, including those of on-the-fly machine-learning runs~\cite{jinnouchi_phase_2019,jinnouchi_--fly_2019}, in which the positions of the learning steps are printed twice. The positions are unwrapped at every MD step and between the written snapshots by detecting whole-number changes in the reduced displacement, which works for any cell shape. In NPT runs, each move of an atom is the change of its reduced coordinates in the current cell, so that neither the unwrapped positions nor the velocities contain the motion of the box. We checked this on synthetic data and on an NPT run of ice VII done with LAMMPS and rewritten as an OUTCAR, but not yet on an NPT run of VASP. Runs without stress (\code{ISIF}~=~0, the default of VASP for molecular dynamics) are also read; in this case, the pressure, the stress tensor, and the enthalpy are written as zero, with a warning. Several runs written one after the other into the same OUTCAR are read as one trajectory, each with its own time step. At each restart, the parser states whether the run continues the former one.
\item \code{AbinitParser.py} (new) reads the molecular-dynamics runs of ABINIT~\cite{gonze_abinit_2020}, either from their history file (\code{\_HIST.nc}, a netCDF file) or, for version 6.4.1, from the text output. The history file has the same layout for every algorithm of molecular dynamics, and holds the positions, the cell, the forces, the velocities, the energy, and the stress of every step. Each record holds the positions just moved. Depending on the algorithm, which the file does not name, the velocities and the kinetic energy of the record are those of these positions or those before the move. The parser determines this for each file, by comparing the velocities with the central differences of the positions. For example, in an isokinetic run of 32 Al atoms the velocities are in the next record, with a relative misfit of 0.004, against 0.18 for the same record. The stress of ABINIT is positive in tension and has no kinetic part; consequently, the parser changes its sign and adds the kinetic tensor. The text output prints two blocks of positions, forces, and velocities per step, one step apart. The parser takes the block whose velocities belong to its positions, which we checked by numerically integrating the velocities along the trajectory. We checked the variable cells and the runs with several elements only on synthetic history files.
\item \code{LAMMPSParser2umd.py} (rewritten) reads the text dumps of LAMMPS~\cite{thompson_lammps_2022} (any columns, orthogonal, restricted, and general triclinic boxes, a box at every frame) and the log file (units, masses, elements, thermodynamic output matched to the frames by step). We checked it on runs with DeePMD~\cite{wang_deepmd-kit_2018} and MACE~\cite{batatia_mace_2022} potentials. In NPT runs, the unwrapped positions are built from the motion in reduced coordinates times the current cell (Section~\ref{sec:corrections}).
\item \code{CP2KParser.py} (new) reads the molecular-dynamics files of CP2K~\cite{kuhne_cp2k_2020}: positions, velocities, forces, energies, stress, and cell. CP2K writes them in separate files, which the parser matches by their MD step. Steps written twice after a restart are kept once. The cell, absent from the trajectory files, is read from the cell file, the input, or the main output. On a run of water with sulfuric acid, the time derivative of the positions equals the velocities, and the mass times the acceleration equals the forces (slopes 1.000000 and 1.000007). Thus, the files are synchronous and in the expected units.
\item \code{CastepParser.py} (new) reads the trajectory file of CASTEP~\cite{clark_first_2005} (\code{.md}), which holds, for every frame and in atomic units, the energies, the temperature, the pressure, the cell, the stress, and the positions, velocities, and forces. The masses are not in this file. However, its kinetic energy equals $\frac12\sum m v^2$ of its velocities to machine precision, so a least-squares fit over a few frames yields the masses of the run, isotopes included. The stress of CASTEP is negative in compression and holds the kinetic part: at the first frame of a run started from an ideal lattice, where the static off-diagonal stress vanishes, adding the kinetic tensor cancels its off-diagonal terms. We checked the parser on a run of iron with a Hugoniostat and on a molecule in a box. Variable and non-orthogonal cells, continued runs, and isotopes were checked on synthetic files.
\item \code{QBoxParser.py} reads the outputs of QBox~\cite{gygi_architecture_2008}; we have not yet checked it on current QBox runs.
\end{itemize}

\begin{sloppypar}
In the opposite direction, \code{umd2out.py} writes XYZ, extended XYZ, VASP POSCAR, LAMMPS data and dump files, and DeepMD training sets, whose energies, forces, and virials are consistent with the free energy that the forces derive from. We checked these files against ASE~\cite{larsen_atomic_2017} and dpdata~\cite{zeng_dpdata_2025}. The \code{build\_umd.py} script builds new structures starting from a snapshot, a POSCAR file, or an empty box: supercells, shuffled sub-cells, inserted molecules, scaled cells, substitutions, removal of molecules, a void along any lattice vector, and Maxwell-Boltzmann velocities. Finally, \code{repair\_umd.py} repairs the UMD files written by former, faulty parsers.
\end{sloppypar}

\section{Workflow and quality checks}\label{sec:workflow}

\begin{figure}[!htbp]
\centering
\includegraphics[width=\textwidth,height=0.75\textheight,keepaspectratio]{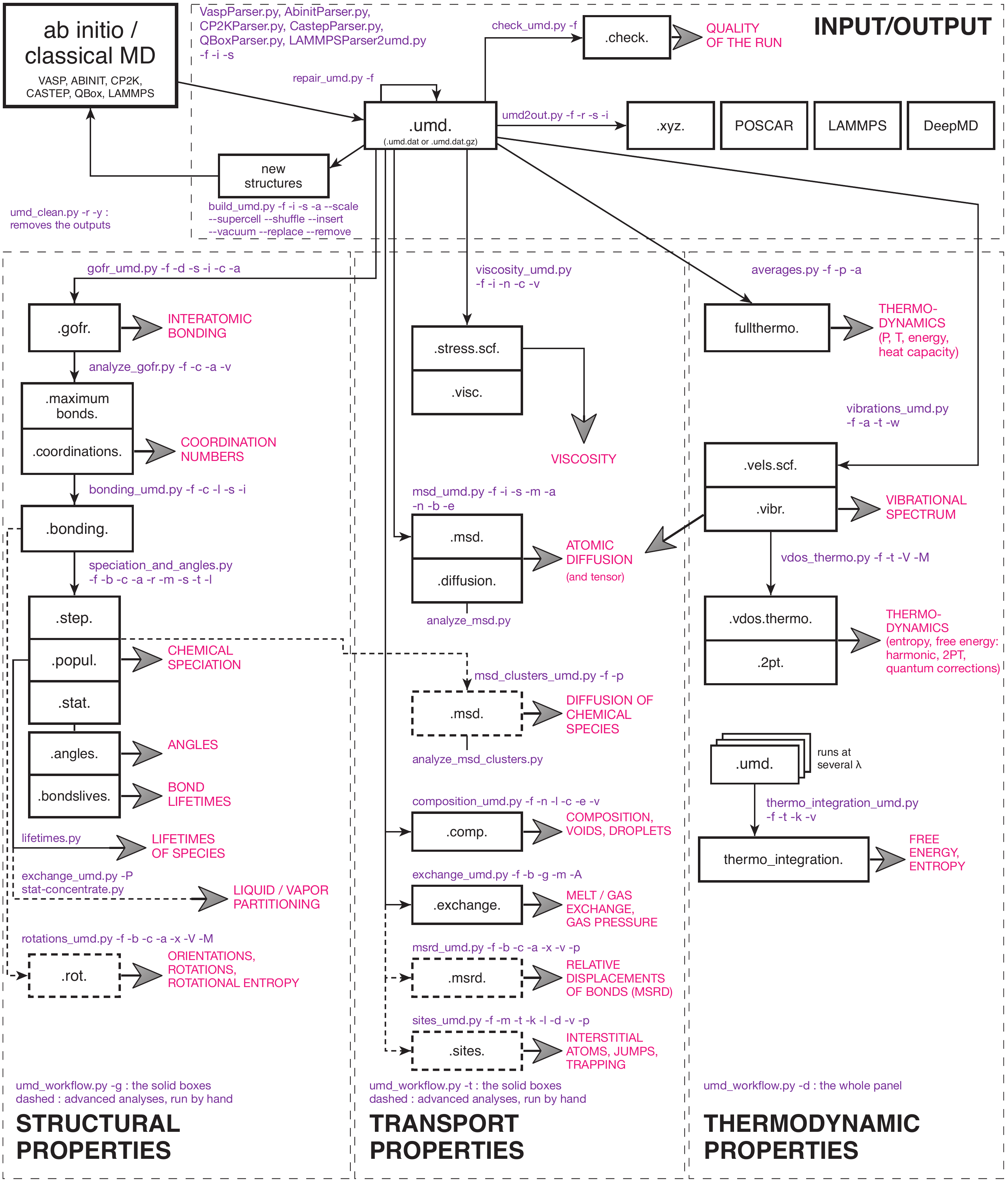}
\caption{The scripts of MAGMATOMIX/UMD and their outputs. The parsers write UMD files. The scripts can be run independently. A general tool, \code{umd\_workflow.py}, can run the basic analyses of the structural, transport, and thermodynamic panels in order after the quality checks of \code{check\_umd.py}. UMD files can be compressed (\code{.umd.dat.gz}); \code{umd\_clean.py} removes the outputs of the package from a folder.}
\label{fig:flowchart}
\end{figure}

Figure~\ref{fig:flowchart} shows the different scripts of the package and how their outputs feed each other. Each script can be run individually. A major upgrade over previous versions is the inclusion of an automated workflow tool that can run all the scripts in order, including their dependencies and tests. 
The \code{umd\_workflow.py} script runs the scripts in three blocks: structure (pair-distribution functions, their automatic analysis, bonds, speciation, angles, lifetimes), transport (mean square displacements, viscosity, compositional fluctuations, and, for runs with a gas phase, the exchange between melt and gas), and thermodynamics (averages, heat capacity, vibrational densities of states, harmonic and two-phase thermodynamics, thermodynamic integration). We leave the specialized analyses (polymerization, diffusion of species, orientations, relative displacements of bonds, interstitial atoms in solids, liquid/vapor partitioning) out of the workflow, to be run by hand; they are dashed in Figure~\ref{fig:flowchart}. Each step runs in its own process. Within \code{umd\_workflow.py}, a step is not repeated when its outputs are newer than its inputs and were written by the same command. As such, changing an option reruns only the affected steps. A summary table collects the main results of all the runs of a folder. The exchange is analyzed only when \code{composition\_umd.py} finds more than 10\% of the volume void. In this case, the summary also gives the void fraction, the area of the interface, and the volume, temperature, and pressure of the gas.

Every workflow starts with \code{check\_umd.py}, which tests a run in one pass and reports each check as OK or WARNING. The checks are:
\begin{enumerate}
\item time steps that are irregular, repeated, or backwards;
\item the consistency of wrapped and unwrapped positions;
\item atomic jumps larger than the velocities allow;
\item drift and jumps of the conserved energy;
\item the length of the time step compared with the fastest atoms;
\item the drift of the center of mass;
\item the net force;
\item drifts of temperature, pressure, and energy;
\item the kinetic temperature against the temperature field;
\item drifts of the cell in NPT runs;
\item the symmetry of the stress tensor;
\item overlaps of the atomic cores;
\item the electronic entropy;
\item the formal charge balance.
\end{enumerate}

\section{Methods}\label{sec:methods}

In this section we give, for each analysis, the definition of the quantities that the scripts write, as they are computed.

\subsection{Notation and conventions}\label{sec:notation}

\paragraph{Cell and distances.} We represent the cell of a snapshot by the matrix $\mathbf{h}$ whose rows are the lattice vectors $\mathbf{a}_1$, $\mathbf{a}_2$, $\mathbf{a}_3$; its volume is $V=|\det\mathbf{h}|$. An atom at the Cartesian position $\mathbf{r}$ has the reduced coordinates $\mathbf{s}=\mathbf{r}\,\mathbf{h}^{-1}$. The vector from atom $a$ to atom $b$ is taken in its nearest image in reduced coordinates, with the cell of the snapshot:
\begin{equation}\label{eq:image}
\mathbf{r}_{ab}=\left[\Delta\mathbf{s}-\mathrm{nint}(\Delta\mathbf{s})\right]\mathbf{h},\qquad \Delta\mathbf{s}=\mathbf{s}_b-\mathbf{s}_a ,
\end{equation}
where nint rounds each component to the nearest integer. This is the shortest vector between the two atoms for every distance up to
\begin{equation}\label{eq:rlim}
r_\mathrm{lim}=\frac12\min_k w_k,\qquad w_k=\frac{V}{|\mathbf{a}_l\times\mathbf{a}_m|} ,
\end{equation}
where $w_k$ is the distance between the two faces of the cell that $\mathbf{a}_k$ joins ($k$, $l$, $m$ a permutation of 1, 2, 3). Equations~\ref{eq:image} and~\ref{eq:rlim} hold for any cell shape, and are applied with the cell of each snapshot in NPT runs.

\paragraph{Averages over time.} For two quantities $A$ and $B$ known at $n$ snapshots separated by $\Delta t$, we average the correlation at the lag $t=m\Delta t$ over all the time origins $t_0$:
\begin{equation}\label{eq:corr}
\langle A(t_0)B(t_0+t)\rangle=\frac{1}{n-m}\sum_{k=0}^{n-m-1}A_k\,B_{k+m} .
\end{equation}
We compute it for all the lags at once using fast Fourier transforms (FFT) of the series, padded with zeros to $2n$, so that it is not cyclic. In the following, $\langle\ldots\rangle$ is this average over the time origins, or the average over the snapshots for a quantity of a single time.

\paragraph{Statistical errors.} Successive snapshots are correlated. Consequently, the error of the mean $\bar A$ of a series of $n$ values is not $s/\sqrt n$, with $s$ its standard deviation, but
\begin{equation}\label{eq:tau}
\sigma_{\bar A}=s\sqrt{\frac{2\tau}{n}},\qquad \tau=\frac12+\sum_{m=1}^{m_0-1}\rho(m) ,
\end{equation}
where $\rho(m)$ is the normalized autocorrelation of the series (Eq.~\ref{eq:corr}), $m_0$ its first zero, and $\tau$ the integrated autocorrelation time in snapshots~\cite{sokal_monte_1997}; $n/2\tau$ is the number of independent samples. We remove the linear trend of the series before computing $\rho(m)$, as it would otherwise inflate $\tau$ and hide itself. For quantities that are not means, like diffusion coefficients, viscosities, and spectra, we cut the run into consecutive blocks and compute the quantity on each block. The error is then the standard error over the blocks, scaled to the whole run where the estimate of a block differs from that of the run (Eq.~\ref{eq:Derr}).

\subsection{Structure}

\paragraph{Pair-distribution functions.} The \code{gofr\_umd.py} script computes the pair distribution functions between atom type $i$ and $j$, $g_{ij}(r)$, which extracts the relative geometrical relation between all pairs of $i-j$ atoms. Let $n_{ij}(r)$ be, in one snapshot, the number of ordered pairs of an atom of element $i$ and another atom of element $j$ whose distance (Eq.~\ref{eq:image}) lies between $r$ and $r+\Delta r$. Then
\begin{equation}\label{eq:gofr}
g_{ij}(r)=\frac{\langle V\,n_{ij}(r)\rangle}{N_i\,(N_j-\delta_{ij})\;\frac{4\pi}{3}\left[(r+\Delta r)^3-r^3\right]} ,
\end{equation}
where $N_i$ and $N_j$ are the numbers of atoms of the two elements and the average is over the snapshots, each with its own volume $V$. With $N_i(N_j-\delta_{ij})$ pairs, $g\to1$ at large $r$ for both like and unlike pairs, in any cell, including NPT runs. The running coordination number, i.e. the mean number of atoms $j$ within $r$ of an atom $i$, is
\begin{equation}\label{eq:int}
\mathrm{Int}_{ij}(r)=\frac{1}{N_i}\Big\langle\sum_{r'<r}n_{ij}(r')\Big\rangle ,
\end{equation}
which equals $4\pi\,\frac{N_j-\delta_{ij}}{V}\int_0^r g_{ij}(r')\,r'^2dr'$ at constant volume. The first peak of the $g_{ij}(r)$ is the most likely interatomic distance between atoms $i$ and $j$, and the integral gives the coordination number of $i$ by $j$. The function is exact up to $r_\mathrm{lim}$ (Eq.~\ref{eq:rlim}), half the smallest distance between opposite faces of the cell, which is the largest $r$ computed - larger distances find the periodic images of the structure. The \code{analyze\_gofr.py} script finds, for every pair, the first maximum $r_\mathrm{max}$, the first minimum $r_\mathrm{min}$ (the bond cutoff), the coordination number, and the mean distance of the first shell:
\begin{equation}\label{eq:cn}
\mathrm{CN}_{ij}=\mathrm{Int}_{ij}(r_\mathrm{min}),\qquad \bar r_{ij}=\frac{\int_0^{r_\mathrm{min}}r^3g_{ij}(r)\,dr}{\int_0^{r_\mathrm{min}}r^2g_{ij}(r)\,dr} .
\end{equation}
This is a visual tool. A peak counts when its prominence exceeds ten times the noise in the local region of the smoothed $g(r)$, estimated from the median absolute deviation of its second differences. The maximum and the minimum are obtained from cubic fits over at most 1~\AA. An optional interactive mode lets the user correct any pair by two clicks.

\paragraph{Bonds, speciation and angles.} The \code{bonding\_umd.py} script finds the bonds of every snapshot from the cutoffs: two atoms $a$ and $b$, of elements $i$ and $j$, are considered to be bonded when $|\mathbf{r}_{ab}|<r_\mathrm{min}^{ij}$. The atoms are sorted into sub-cells wider than the longest bond along each lattice direction, and each pair is compared once, in its nearest image. The \code{speciation\_and\_angles.py} script then builds the chemical species from these bonds: a central atom with its bonded neighbors (\code{-r 1}), further coordination spheres (\code{-r 2}, \ldots), or whole polymerized clusters (\code{-r 0}). It writes the population and the lifetime of every species, the angles between bonds, and the lifetimes of the individual bonds. We compute the angle at a central atom $c$ between its bonds to the atoms $a$ and $b$ from the two bond vectors, each in its own nearest image with the cell of its snapshot: $\cos\theta_{acb}=\mathbf{r}_{ca}\cdot\mathbf{r}_{cb}/(|\mathbf{r}_{ca}||\mathbf{r}_{cb}|)$. The lifetime of a species, or of a bond, is the number of consecutive snapshots in which it is found, times the interval between them. The free atoms are species of their own.

But a geometric bond can also be a mere close approach of two atoms. A minimum lifetime (\code{-m}) leaves out the species that last less than a given time. One vibration of the bond, read from the vibrational spectrum, is a natural choice. For example, for carbon in a shocked carbonated chondritic melt, a minimum lifetime of 22-26~fs removed the transient C-Fe clusters, and values of 0, 26, and 40~fs gave the same trends~\cite{saurety_carbonated_2026}.

\paragraph{Orientations of molecules.} The \code{rotations\_umd.py} script follows molecular units, i.e. a central atom with its bonded neighbors of a given composition (H$_2$O, NH$_3$, CH$_4$, SO$_4$, OH), which it takes from the bonding file. A unit keeps its identity through short losses of its composition (50~fs by default), during which it is left out. Its orientation is the sum of its bond vectors, a geometric dipole. For units without a dipole, like CH$_4$ or SO$_4$, we use instead the set of the bond directions, through the Legendre polynomials of orders 1 to 4 computed with spherical harmonics. The script yields the orientational correlations between units as a function of their distance, between first neighbors, and between hydrogen-bonded neighbors. It also yields the Kirkwood factor~\cite{kirkwood_dielectric_1939}, the self and collective time correlations of the orientations, as well as the distribution of the orientations on the sphere with its entropy.

For a unit $i$ with $k$ bonds, of vectors $\mathbf{b}_{ia}$ and unit vectors $\hat{\mathbf{b}}_{ia}$, the dipole axis is $\mathbf{u}_i=\sum_a\mathbf{b}_{ia}/|\sum_a\mathbf{b}_{ia}|$. It is used when $|\sum_a\hat{\mathbf{b}}_{ia}|/k$ exceeds 0.2 on average (0.6 for H$_2$O, 0.4-0.5 for NH$_3$, 0 for CH$_4$). The correlations between two units $i$ and $j$ whose central atoms are at the distance $r$, along the unit vector $\hat{\mathbf{r}}_{ij}$, are $\langle\mathbf{u}_i\cdot\mathbf{u}_j\rangle_r$, $\langle P_2(\mathbf{u}_i\cdot\mathbf{u}_j)\rangle_r$, and the dipolar factor $\langle3(\mathbf{u}_i\cdot\hat{\mathbf{r}}_{ij})(\mathbf{u}_j\cdot\hat{\mathbf{r}}_{ij})-\mathbf{u}_i\cdot\mathbf{u}_j\rangle_r$, with $P_l$ the Legendre polynomial of order $l$. The Kirkwood factor of the $N_u$ units, within $r$ and for the whole cell, and the time correlations of the orientation of a unit along its life, are
\begin{equation}\label{eq:kirkwood}
\begin{gathered}
G_K(r)=1+\frac{1}{N_u}\Big\langle\sum_i\sum_{j\ne i,\;r_{ij}<r}\mathbf{u}_i\cdot\mathbf{u}_j\Big\rangle,\qquad
G_K=\frac{\big\langle|\sum_i\mathbf{u}_i|^2\big\rangle}{N_u},\\
C_l(t)=\big\langle P_l\big(\mathbf{u}_i(t_0)\cdot\mathbf{u}_i(t_0+t)\big)\big\rangle .
\end{gathered}
\end{equation}
For units without a dipole axis, the orientation of order $l$ is the vector $\mathbf{Q}_l(i)=\sum_a\mathbf{R}_l(\hat{\mathbf{b}}_{ia})$ of the $2l+1$ real spherical harmonics summed over the bonds. According to the addition theorem, $\mathbf{Q}_l(i)\cdot\mathbf{Q}_l(j)=\sum_{a,b}P_l(\hat{\mathbf{b}}_{ia}\cdot\hat{\mathbf{b}}_{jb})$. Thus, the correlation of two units, normalized by its value inside a unit, is
\begin{equation}\label{eq:Kl}
K_l(r)=\frac{\langle\mathbf{Q}_l(i)\cdot\mathbf{Q}_l(j)\rangle_r}{\langle|\mathbf{Q}_l(i)|^2\rangle} ,
\end{equation}
which is 1 for two units with the same orientation. Only the orders that the shape of the unit allows are kept: for a tetrahedron $|\mathbf{Q}_1|^2=|\mathbf{Q}_2|^2=0$, and the first orders are $l=3$ and $l=4$. The Kirkwood factors and the time correlations of Eq.~\ref{eq:kirkwood} are then written with $\mathbf{Q}_l$ in place of $\mathbf{u}$, normalized by $\langle|\mathbf{Q}_l|^2\rangle$; the collective time correlation is that of $\sum_i\mathbf{Q}_l(i)$. Finally, the orientations on the sphere are counted in $n_b$ bins of equal solid angle, holding the fractions $p_b$. The entropy of their distribution is $S_\mathrm{map}=-k_B\sum_bp_b\ln(n_bp_b)$ per unit, relative to free rotation ($S_\mathrm{map}=0$).

Starting from the velocities, we split the motion of each unit into translation, rotation, and internal vibrations. The rotation is described in the frame of the unit, which follows the Kabsch rotation~\cite{kabsch_solution_1976} of its shape at the start of its life onto its current shape. We obtain the entropy of each part by the two-phase model for molecules~\cite{lin_two-phase_2010,pascal_thermodynamics_2011}, with the symmetry number of the unit found from its geometry. The velocity of an atom $a$ of the unit is $\mathbf{v}_a=\mathbf{V}+\boldsymbol{\omega}\times(\mathbf{r}_a-\mathbf{R})+\mathbf{w}_a$, with $\mathbf{R}$ and $\mathbf{V}$ the position and the velocity of the center of mass, $\boldsymbol{\omega}$ the angular velocity (the angular momentum divided by the tensor of inertia), and $\mathbf{w}_a$ the rest. The densities of states of the three motions are the spectra (Eq.~\ref{eq:vdos}) of the mass-weighted signals: $\sqrt M\,\mathbf{V}$ for the translation, $\sqrt{I_A}\,\omega_A$, $\sqrt{I_B}\,\omega_B$, $\sqrt{I_C}\,\omega_C$ along the principal axes of inertia of the unit for the rotation, and $\sqrt{m_a}\,\mathbf{w}_a$ for the vibrations. Per unit of $k+1$ atoms they integrate to 3, 3 (2 for a linear unit), and $3(k+1)-6$ ($3(k+1)-5$) modes, respectively. Both the translation and the rotation are split into a gas-like and a solid-like part (Eqs.~\ref{eq:fluidicity}-\ref{eq:s2pt}, with the mass of the unit). The gas-like modes of the rotation carry the entropy of the classical rigid rotor,
\begin{equation}\label{eq:rotor}
\frac{S_R}{k_B}=\ln\left[\frac{\sqrt\pi\,e^{3/2}}{\sigma}\left(\frac{T^3}{\Theta_A\Theta_B\Theta_C}\right)^{1/2}\right],\qquad \Theta_A=\frac{h^2}{8\pi^2I_Ak_B} ,
\end{equation}
with $\sigma$ the symmetry number ($S_R/k_B=1+\ln(T/\sigma\Theta)$ for a linear unit), and the internal modes are quantum harmonic oscillators (Eq.~\ref{eq:harmonic}). The volume of a unit sets the density of its hard-sphere fluid. When the units fill the cell, like in pure water, it is the volume of the cell per unit. When they do not, like H$_2$O or CO$_2$ in a silicate melt, it is the sum of the Voronoi cells of its atoms (see below), an atom shared by $k$ units counting $1/k$ in each. For example, the water molecules of the hydrous andesite melt at 3000~K hold 0.8\% of the atoms: the cell would give each of them 3050~\AA$^3$, while the Voronoi cells give 40~\AA$^3$, and the translational fluidicity rises from 0.15 to 0.32. The volume can also be given, or taken from Bader analyses~\cite{henkelman_fast_2006} of selected snapshots. For example, in ice VII at 500~K (a DeePMD run in LAMMPS) every water molecule has two hydrogen-bonded neighbors and keeps its orientation over 50~ps. In liquid water at 324~K (the CP2K run) the fluidicities of translation and rotation are 0.30 and 0.05, respectively, close to those of Lin et al.~\cite{lin_two-phase_2010}.

\paragraph{Relative displacements of bonds.} The \code{msrd\_umd.py} script computes the mean square relative displacements (MSRD) of the bonds of coordination polyhedra (SiO$_4$, MgO$_6$, \ldots), the quantities measured by EXAFS~\cite{fornasini_extended_2004,fornasini_exafs_2015}. A polyhedron is followed by its central atom, from the bonding file, as long as it keeps the same neighbors. For each bond, the relative position $\mathbf{b}=\mathbf{r}_\mathrm{O}-\mathbf{r}_\mathrm{Si}$ cancels the translation of the polyhedron, and
\begin{equation}
\mathrm{MSRD}_\alpha(t)=\left\langle\left[\left(\mathbf{b}(t_0+t)-\mathbf{b}(t_0)\right)\cdot\mathbf{e}_\alpha(t_0)\right]^2\right\rangle
\end{equation}
is averaged over the bonds and all time origins by FFT, along the bond ($\alpha=\parallel$) and along two transverse directions. The first one, $\perp_1$, lies in the Si-O-Si plane when the O is bridging, or in the plane of the bond and of the nearest other O of the polyhedron otherwise. The second one, $\perp_2$, is normal to that plane. The bridging and the non-bridging bonds are treated separately. In the frame of the cell, the transverse MSRD includes the rotation of the polyhedron. In the frame of the polyhedron, where its rigid rotation between $t_0$ and $t_0+t$ is removed by the Kabsch fit~\cite{kabsch_solution_1976}, only its deformation remains.

The script also yields the static values: the mean bond length $\langle r\rangle$, its variance $\sigma^2_r$ (the Debye-Waller factor of the distance) and third cumulant, and the parallel and perpendicular MSRDs $\sigma^2_\parallel$ and $\sigma^2_\perp$ about the mean positions of the atoms, whose distance $R_0$ differs from $\langle r\rangle$ by about $\sigma^2_\perp/2R_0$. In the pyrolite melt at 3000~K (Section~\ref{sec:example}), the Si-O bonds have $\langle r\rangle=1.707$~\AA\ and $\sigma^2_r=0.020$~\AA$^2$; the bridging bonds are longer than the non-bridging ones (1.758 and 1.684~\AA, respectively). In the frame of the tetrahedra, $\sigma^2_\parallel=0.018$ and $\sigma^2_\perp=0.095$~\AA$^2$, and $\langle r\rangle-R_0=0.0283$~\AA\ matches $\sigma^2_\perp/2R_0=0.0284$~\AA. On a synthetic run of SiO$_4$ and Si$_2$O$_7$ units that turn, drift, and vibrate in a deforming triclinic cell, every value equals that of a brute-force computation.

\subsection{Transport}

\paragraph{Diffusion.} The \code{msd\_umd.py} script computes the mean square displacements (MSDs) per element, per atom, and along any set of axes, using the FFT algorithm over all time origins~\cite{calandrini_nmoldyn_2011}. For the $N_e$ atoms of element $e$, with $\mathbf{r}_i$ the unwrapped positions,
\begin{equation}\label{eq:msd}
\mathrm{MSD}_e(t)=\frac{1}{N_e}\sum_{i\in e}\left\langle\left|\mathbf{r}_i(t_0+t)-\mathbf{r}_i(t_0)\right|^2\right\rangle ,
\end{equation}
for lags up to half the run. The self-diffusion coefficient follows from the Einstein relation:
\begin{equation}\label{eq:einstein}
D_e=\lim_{t\to\infty}\frac{1}{6}\frac{d}{dt}\mathrm{MSD}_e(t) ,
\end{equation}
and we obtain it as the slope of a linear fit of the MSD divided by 6. Along a unit vector $\hat{\mathbf{n}}$, the displacements are projected as $\langle[(\mathbf{r}_i(t_0+t)-\mathbf{r}_i(t_0))\cdot\hat{\mathbf{n}}]^2\rangle$, and the slope is divided by 2. After the ballistic regime, the atoms still move within the cage of their neighbors. In a melt, this cage adds 1-2~\AA$^2$ to the MSD and relaxes over 0.3-2~ps; over this time the slope of the MSD decreases toward $6D$, and a fit that starts too early overestimates $D$. Thus, we start the fit at the end of the cage regime. The ballistic regime ends at the first time where the local exponent $d\ln\mathrm{MSD}/d\ln t$, averaged over a factor 1.3 in time, falls below 1.2. From there, we compare the slope of the MSD over $[t,2t]$, for $t$ growing by factors of 1.1, with the late slope, fitted from 9.4 to 37.5\% of the run, i.e. over the last factor 4 of the usable lags. The fit starts at $2t$, with $t$ the last time where the slope exceeds the late slope by more than 10\%, and it ends at four times its start, within 7.5-37.5\% of the run. When the slope still exceeds the late one at the end of the comparison, the run is too short for the linear regime: we fit the late window, and $D$ is an upper bound. On synthetic trajectories with a cage and vibrations, this window overestimates $D$ by 1\% for runs of 20~ps and by 8\% for runs of 3~ps, against 32-46\% and 75-93\% when the fit starts at the end of the ballistic regime. The window can also be set by hand, or by two clicks on the plot of each MSD. We estimate the error from the spread of $D$ over $n$ consecutive blocks, scaled to the length of the fit window of the whole run:
\begin{equation}\label{eq:Derr}
\sigma_D = \mathrm{std}(D_\mathrm{blocks})\,\sqrt{\frac{t_\mathrm{end,full}}{n\,t_\mathrm{end,block}}}.
\end{equation}
For each element, $n$ is the largest number of blocks, up to 5, whose fits reach 1.5 times the start of its window. On synthetic random walks, the ratio of the reported error to the true scatter is 0.83-1.08. The error of the linear regression, which is often reported instead, is about 200 times too small. With 2 or 3 blocks, the error itself is uncertain by 50-70\%. We also report the exponent $\alpha$ of $\mathrm{MSD}-c\propto t^\alpha$ over the fit window, with $c$ the intercept of the linear fit, i.e. the offset due to the cage, and a warning when $\alpha$ lies outside 0.9-1.1. A second warning flags the elements whose MSD grows less over the fit window than $c$: their atoms stay in their cage during the run, like in a solid, and their $D$ is not significant. With \code{-a tensor}, the script gives the full diffusion tensor $\mathbf{D}$, defined by
\begin{equation}\label{eq:tensor}
\left\langle\Delta r_\alpha(t)\,\Delta r_\beta(t)\right\rangle=2D_{\alpha\beta}\,t,\qquad D_{\hat{\mathbf{n}}}=\hat{\mathbf{n}}\cdot\mathbf{D}\cdot\hat{\mathbf{n}} ,
\end{equation}
with $\Delta\mathbf{r}(t)=\mathbf{r}_i(t_0+t)-\mathbf{r}_i(t_0)$ and the average over the atoms of the element and the time origins. The diagonal terms are obtained from the MSDs along $x$, $y$, and $z$, and the off-diagonal ones from the MSDs along the diagonals $(\hat{\boldsymbol\alpha}+\hat{\boldsymbol\beta})/\sqrt2$, which are $\frac12(\langle\Delta r_\alpha^2\rangle+\langle\Delta r_\beta^2\rangle)+\langle\Delta r_\alpha\Delta r_\beta\rangle$. The trace of $\mathbf{D}$ divided by 3 is the coefficient of Eq.~\ref{eq:einstein}. The eigenvalues and the eigenvectors of $\mathbf{D}$ are the principal diffusion coefficients and their directions, respectively. Finally, \code{msd\_clusters\_umd.py} computes the MSD of the center of mass $\sum_am_a\mathbf{r}_a/\sum_am_a$ of each species found by the speciation analysis, over its life.

\paragraph{Viscosity.} The \code{viscosity\_umd.py} script computes the shear viscosity by the Green-Kubo relation~\cite{green_markoff_1954,kubo_statistical-mechanical_1957} from the five independent components of the traceless stress tensor $N=\sigma-p\mathbf{1}$, with the weights of Daivis and Evans~\cite{daivis_comparison_1994}:
\begin{equation}
\eta = \frac{V}{k_BT}\int_0^{t}\Big[\tfrac15\sum_{a<b}\langle N_{ab}(0)N_{ab}(t')\rangle + \tfrac{2}{15}\cdot\tfrac34\sum_{a}\langle N_{aa}(0)N_{aa}(t')\rangle\Big]dt' .
\end{equation}
Here $\sigma$ is the stress tensor of the UMD file, with its kinetic part, $p$ is a third of its trace, and $V$ and $T$ are the mean volume and temperature of the run. The autocorrelations are computed by FFT over all time origins (Eq.~\ref{eq:corr}), on the fluctuations about the mean of the whole run. However, removing the mean of a run of length $T_\mathrm{run}$ lowers the running integral $\eta_\mathrm{raw}(t)$ by about $2\eta\,t/T_\mathrm{run}$. We correct this at the end of the integral, $t_\mathrm{end}$:
\begin{equation}\label{eq:etabias}
\eta=\frac{\eta_\mathrm{raw}(t_\mathrm{end})}{1-2\,t_\mathrm{end}/T_\mathrm{run}} .
\end{equation}
By default $t_\mathrm{end}$ is half a block, and the error of $\eta$ is the standard error over four blocks. A warning flags a running integral that still rises over its second half. We also tested automatic windows~\cite{sokal_monte_1997} and the double-exponential fit of the time-decomposition method~\cite{zhang_reliable_2015}, and eventually rejected both. Melts have a small but long tail of the stress autocorrelation, which the automatic window cuts (by a factor of 2.7 for a hydrous andesite melt), while the fit was unstable with few blocks.

\paragraph{Velocity autocorrelation.} The \code{vibrations\_umd.py} script computes the velocity autocorrelation function (VACF) of each element, which yields its diffusion coefficient from the Green-Kubo integral~\cite{green_markoff_1954,kubo_statistical-mechanical_1957}, with block errors:
\begin{equation}\label{eq:vacf}
C_e(t)=\frac{1}{N_e}\sum_{i\in e}\left\langle\mathbf{v}_i(t_0)\cdot\mathbf{v}_i(t_0+t)\right\rangle,\qquad D_e=\frac13\int_0^{t_\mathrm{end}}C_e(t)\,dt .
\end{equation}
Along one axis, the velocities are projected and the factor $\frac13$ is dropped. The coefficients of Eqs.~\ref{eq:einstein} and~\ref{eq:vacf} are equal for a long run. But over the windows of a short run, they differ when the system is not yet diffusive. The spectrum of $C_e(t)$ is the vibrational density of states (Eq.~\ref{eq:vdos}).

\paragraph{Compositional fluctuations.} The \code{composition\_umd.py} script counts the atoms of each element in a grid of sub-cells. These are 5~\AA\ wide by default and are defined in reduced coordinates; as such, the grid works for any cell shape, including in NPT runs. Let $N_{X,c}$ be the number of atoms of element $X$ in the sub-cell $c$ of a snapshot, $N_c=\sum_XN_{X,c}$, $n_c$ the number of sub-cells, $N_X$ and $N$ the numbers of atoms of $X$ and of all elements in the cell, and $x_X=N_X/N$. For each chemical element, we compare the variance of the counts with that of ideal mixing. In this reference, every atom is anywhere in the cell independently of the others, i.e. a binomial law of probability $1/n_c$:
\begin{equation}\label{eq:countratio}
R_X=\frac{\Big\langle\frac{1}{n_c}\sum_c\big(N_{X,c}-N_X/n_c\big)^2\Big\rangle}{N_X\,\frac{1}{n_c}\big(1-\frac{1}{n_c}\big)} .
\end{equation}
The ratio is 1 for ideal mixing, below 1 in a dense liquid, and above 1 when the atoms gather. The correlation of the counts of two elements $X$ and $Y$ is $\langle\mathrm{cov}_{XY}\rangle/\sqrt{\langle\mathrm{cov}_{XX}\rangle\langle\mathrm{cov}_{YY}\rangle}$, with $\mathrm{cov}_{XY}=\frac{1}{n_c}\sum_c(N_{X,c}-N_X/n_c)(N_{Y,c}-N_Y/n_c)$ in each snapshot. The concentration-fluctuation ratio removes the density fluctuations. It compares the composition of each sub-cell with that of a random alloy holding the same number of atoms, whose elements are drawn from the whole cell without replacement, i.e. a hypergeometric law:
\begin{equation}\label{eq:concratio}
R^{c}_X=\left\langle\frac{\sum_c\big(N_{X,c}-x_XN_c\big)^2}{x_X(1-x_X)\sum_cN_c\,\dfrac{N-N_c}{N-1}}\right\rangle .
\end{equation}
It is exactly 1 for a random alloy, above 1 for segregation, and below 1 for chemical order. Its value in each quarter of the run, with its own error, flags a change, like the onset of segregation.

The voids are the sub-cells whose density of the melt elements is below 0.2 of that of the condensed phase. The reference is the density that the melt atoms see, $\sum_c\rho_c^2/\sum_c\rho_c$, which the voids hardly lower. The voids and the dense regions are connected across the periodic faces and followed in time. In this way, the script yields the void fraction, the droplets and bubbles with their lifetimes, splits, and mergers, and the fraction of each element in the condensed phase and in the voids. Correlations in time separate passing fluctuations from heterogeneities that persist.

\paragraph{Exchange between phases.} The \code{exchange\_umd.py} script follows the atoms across the interface between two phases. One phase, A, is defined by the density of a set of elements, smoothed by a Gaussian of width $\sigma=2.4$~\AA\ on a grid of 1~\AA, in the metric of the cell:
\begin{equation}\label{eq:density}
\rho(\mathbf{r})=\sum_{i\in\mathrm{A}}\frac{1}{(2\pi\sigma^2)^{3/2}}\exp\left(-\frac{|\mathbf{r}-\mathbf{r}_i|^2}{2\sigma^2}\right) .
\end{equation}
Its surface lies at half the density of its bulk, $\rho_b$. An atom at $\mathbf{r}_i$ is
\begin{equation}\label{eq:states}
\text{in A if}\ \min_{|\mathbf{r}-\mathbf{r}_i|\le\delta}\rho(\mathbf{r})>\tfrac12\rho_b,\qquad
\text{in B if}\ \max_{|\mathbf{r}-\mathbf{r}_i|\le\delta}\rho(\mathbf{r})<\tfrac12\rho_b ,
\end{equation}
and in the interface, I, otherwise. The distance is $\delta=1.2816\,\sigma=3.1$~\AA. Across a flat surface, the smoothed density is an error function that reaches 10\% and 90\% of $\rho_b$ at $\delta$ on either side; thus, the interface is the 10-90\% zone, $2\delta$ thick. We use a distance rather than thresholds on the density at the atom, because the smoothed density fluctuates by several percent inside a bulk melt.

From the paths of the atoms between the three states, we obtain the rates of exchange in both directions, the residence times, the probabilities that an atom reaching the interface crosses it, the fluxes in time with the onset of equilibrium, and the partition coefficients between the two phases. An atom changes phase when it goes from A to B or back, through the interface or not. For an element with $n_{\mathrm{A}\to\mathrm{B}}$ passages, whose atoms spent in all the time $\tau_\mathrm{A}$ in A, and with $n_\mathrm{A\text{-}I\text{-}B}$ and $n_\mathrm{A\text{-}I\text{-}A}$ visits of the interface from A that ended in B and back in A, respectively,
\begin{equation}\label{eq:rates}
k_{\mathrm{A}\to\mathrm{B}}=\frac{n_{\mathrm{A}\to\mathrm{B}}}{\tau_\mathrm{A}},\qquad
p_{\mathrm{A}\to\mathrm{B}}=\frac{n_\mathrm{A\text{-}I\text{-}B}}{n_\mathrm{A\text{-}I\text{-}B}+n_\mathrm{A\text{-}I\text{-}A}} ,
\end{equation}
and the same from B. The partition coefficients are the ratios of the mean contents of the zones of A and B, without the interface: $D=c_\mathrm{A}/c_\mathrm{B}$ by number density, $K=x_\mathrm{A}/x_\mathrm{B}$ by mole fraction, and $D_\mathrm{mass}=w_\mathrm{A}/w_\mathrm{B}$ by mass fraction.

By default, the elements that define A are those of the melt, i.e. all but the volatiles, and the other phase is its gas, G. The exchanges are then evaporations and condensations, and the crossing probabilities of Eq.~\ref{eq:rates} are the sticking probability of a gas atom and the escape probability of a melt atom. The script also gives the gas temperature from the velocities of its $N_\mathrm{G}$ atoms, the partial pressure of each element from its number density $n_X$ in the gas zone of volume $V_\mathrm{G}$, and the Hertz-Knudsen flux with which the gas hits the interface:
\begin{equation}\label{eq:gas}
T_\mathrm{G}=\frac{\sum_{i\in\mathrm{G}}m_iv_i^2}{3N_\mathrm{G}k_B},\qquad
P_X=n_Xk_BT_\mathrm{G},\qquad
J_X=n_X\sqrt{\frac{k_BT_\mathrm{G}}{2\pi m_X}} .
\end{equation}
The condensation coefficient is the measured flux of condensations, per unit of time and of area of the interface, divided by $J_X$. The partial pressures of atoms are an upper bound when the gas is molecular. Using the bonds from \code{bonding\_umd.py}, the script groups the gas atoms into molecules. The atoms whose molecules are bound to the melt are counted as adsorbed at the interface. The pressure of the $N$ gas molecules is computed by a modified van der Waals law~\cite{davis_degassing_2024}, with the attraction but without the excluded volume,
\begin{equation}\label{eq:vdw}
P=\frac{Nk_BT}{V}-\frac{\big(\sum_mN_m\sqrt{a_m}\big)^2}{N_A^2V^2} ,
\end{equation}
where $N_m$ is the number of gas molecules of species $m$, $a_m$ its van der Waals constant (zero for the species without a tabulated value), and $N_A$ the Avogadro constant. We consider two definitions of the gas volume $V$: the gas zone, and the space outside the half-density surface. The \code{exchange\_umd.py} script replaces \code{liquid\_and\_vapor\_speciation.py}, whose liquid/vapor split of the species is now its option \code{-P}.


The option \code{-c} sets the elements of one of the two condensed phases, so the other phase can be condensed, too. For He between liquid iron and a silicate melt, the field is the density of Fe. The silicate is as dense as the metal, but its density of Fe is far below half that of the metal; hence it is the other phase. The O and Si dissolved in the metal belong to the metal, and the Fe dissolved in the silicate to the silicate. The partition coefficients are then given by number density, mole fraction, and mass fraction, the last being the metal/silicate partition coefficient of geochemistry. We test this option on a synthetic slab of Fe against a slab of Si and O of the same density, with He atoms jumping between their interiors at known rates. The script recovers the rates, the residence times, and the partition coefficient by number density within their errors, and the molar and mass partition coefficients exactly.

\paragraph{Interstitial atoms in solids.} In a solid, a light atom like H diffuses by jumps between the interstitial sites of the lattice, and an impurity may trap it. The \code{sites\_umd.py} script follows each mobile atom from site to site. We first compute the mean lattice of the other atoms, without the drift of the crystal. The sites are the bonds between the first neighbors of this lattice, its atoms (for example the O of an oxide), or the voids between them, obtained from a Delaunay tessellation. Each site $q$ is defined by its $n_q$ lattice atoms, and its center $\mathbf{c}_q$ follows them at every snapshot. The mobile atom $i$ is in the site with the nearest center (Eq.~\ref{eq:image}):
\begin{equation}\label{eq:site}
\mathbf{c}_q(t)=\frac{1}{n_q}\sum_{a\in q}\mathbf{r}_a(t),\qquad q_i(t)=\underset{q}{\arg\min}\,\left|\mathbf{r}_i(t)-\mathbf{c}_q(t)\right| .
\end{equation}
But an atom that vibrates close to the limit between two sites changes its nearest center many times without a real jump. Thus, a site counts only when the atom stays there for a shortest time, by default two periods of its vibration, $2\pi(\langle v^2\rangle/\langle\dot v^2\rangle)^{1/2}$, from its velocities and forces. The script writes the number of jumps as a function of this time, and gives a warning when fewer than 70\% of the jumps remain at twice its value. For example, in ice VII at 500~K the default time of 35~fs yields 68 jumps of the H atoms between the O-O bonds. None of them remains at 70~fs: they are librations of the molecules, and the time must be set by hand.

When an impurity is given as a trap, the sites next to it form the trap, and the other sites are sorted into successive shells around it. From the times $t_\mathrm{in}$ and $t_\mathrm{out}$ that the mobile atoms spend in the $N_\mathrm{in}$ sites of the trap and in the $N_\mathrm{out}$ other sites, and from the numbers of escapes $n_\mathrm{esc}$ and of captures $n_\mathrm{cap}$, we obtain the residence time in the trap and the free energy of one of its sites relative to the others:
\begin{equation}\label{eq:trap}
\tau_\mathrm{trap}=\frac{t_\mathrm{in}}{n_\mathrm{esc}},\qquad
\Delta F=-k_BT\ln\frac{t_\mathrm{in}/N_\mathrm{in}}{t_\mathrm{out}/N_\mathrm{out}} .
\end{equation}
The free energy is also given for each shell. The errors come from the number of events and not from the number of snapshots: $\tau_\mathrm{trap}/\sqrt{n_\mathrm{esc}}$ and $k_BT\,(1/n_\mathrm{esc}+1/n_\mathrm{cap})^{1/2}$, respectively. Consequently, ten escapes yield the residence time within about 30\%, whatever the length of the run. The script also compares the size of the sites with and without the atom, and averages it around the jumps, which shows whether the lattice opens before or after the atom moves. It stops when the lattice itself diffuses, like in a melt. For now, the trap must be an atom; a vacancy cannot be a trap.

\subsection{Thermodynamics}

\paragraph{Averages and errors.} The \code{averages.py} script gives the mean of any field of a UMD file. The error of the mean is computed from the integrated autocorrelation time $\tau$~\cite{sokal_monte_1997} (Eq.~\ref{eq:tau}), and is flagged as a lower bound when the run has fewer than 50 independent samples, $n/2\tau$. On correlated synthetic series this error is 0.99-1.01 of the true scatter, whereas the blocking selection used before gave errors 3-10 times too small. With \code{averages.py -a} the script writes the full thermodynamics of a set of runs: density, pressure, temperature, energy per atom, and the heat capacity
\begin{equation}\label{eq:cv}
C_V = \frac{\langle\delta U^2\rangle}{k_BT^2} + \frac32 Nk_B ,
\end{equation}
with $U$ the potential energy, $\langle\delta U^2\rangle=\langle U^2\rangle-\langle U\rangle^2$ its fluctuations in the canonical ensemble (NVT runs only), and the second term the kinetic part. The script detects for each file whether the energy field includes the kinetic energy of the ions. It also flags the drifts over the run and the kinetic-energy fluctuations off the canonical value.

\paragraph{Vibrational density of states.} We obtain the vibrational density of states (vDOS) of element $e$ as the mass-weighted cosine transform of its VACF (Eq.~\ref{eq:vacf}),
\begin{equation}\label{eq:vdos}
g_e(\nu)=\frac{4N_em_e}{k_BT}\int_0^{t_w}C_e(t)\,w(t)\cos(2\pi\nu t)\,dt,\qquad w(t)=\frac12\left[1+\cos\frac{\pi t}{t_w}\right] ,
\end{equation}
written in states per cm$^{-1}$, with $T$ the mean temperature of the run. It integrates to $3N_e$ times the ratio of the kinetic to the nominal temperature, since $m_eC_e(0)=3k_BT_\mathrm{kin}$; the total vDOS is the sum over the elements. Here $w(t)$ is a Hann taper~\cite{harris_use_1978} over the length $t_w$ of the VACF used (by default half a block), which suppresses the truncation ringing. The resulting width of a peak is about $33000/t_w$~cm$^{-1}$, with $t_w$ in fs. At zero frequency the vDOS measures the diffusion. From Eqs.~\ref{eq:vacf} and~\ref{eq:vdos}, for a VACF that has decayed within $t_w$,
\begin{equation}\label{eq:g0}
g_e(0)=\frac{12\,N_em_eD_e}{k_BT} ,
\end{equation}
and thus it vanishes for a solid and is finite for a liquid. We estimate the error band from the spread of the vDOS of the blocks, scaled to the whole run by the variance of a Blackman-Tukey estimate~\cite{blackman_measurement_1958,blackman_measurement_1958a,priestley_spectral_1981}. On synthetic data, the ratio of error to scatter is 0.92-1.03. A test also compares the vDOS of the two halves of the run within these errors.

Based on the vDOS, \code{vdos\_thermo.py} computes the harmonic zero-point energy, energy, free energy, entropy, and heat capacity, as well as the quantum corrections to be added to the classical MD values~\cite{berens_thermodynamics_1983}. Each is an integral of the vDOS, normalized to $3N_e$ modes, with the weight of a quantum harmonic oscillator of reduced frequency $x=h\nu/k_BT$:
\begin{equation}\label{eq:harmonic}
\begin{aligned}
E_\mathrm{ZP}&=\int g(\nu)\,\frac{h\nu}{2}\,d\nu, &
E&=\int g(\nu)\,\frac{h\nu}{2}\coth\frac{x}{2}\,d\nu, \\
F&=k_BT\int g(\nu)\,\ln\Big(2\sinh\frac{x}{2}\Big)\,d\nu, &
S&=k_B\int g(\nu)\left[\frac{x}{2}\coth\frac{x}{2}-\ln\Big(2\sinh\frac{x}{2}\Big)\right]d\nu, \\
C_V&=k_B\int g(\nu)\,\frac{x^2e^x}{(e^x-1)^2}\,d\nu . &&
\end{aligned}
\end{equation}
The classical harmonic oscillator has the weights $k_BT$, $k_BT\ln x$, $k_B(1-\ln x)$, and $k_B$ for $E$, $F$, $S$, and $C_V$, respectively. The quantum corrections $\delta E$, $\delta F$, $\delta S$, $\delta C_V$ are the differences of the quantum and classical integrals. They are to be added to the values of the classical MD, for example to the $C_V$ of Eq.~\ref{eq:cv}. The frequencies are those of the MD at its temperature, and thus they include its anharmonicity. The weights of $F$ and $S$ diverge as $\ln\nu$ at zero frequency. Consequently, the harmonic $F$ and $S$ are not defined when $g(0)>0$, but the corrections and $C_V$ remain valid. We propagate the errors of the vDOS to these integrals. With the Hann taper, the noise of the vDOS is correlated over about $44000/t_w$~cm$^{-1}$. The normalization to $3N_e$ modes removes the fluctuations of the number of modes; as such, we replace each weight $f(\nu)$ by $f(\nu)-\langle f\rangle$ in the errors, with $\langle f\rangle$ its mean over the modes. On synthetic runs with a known spectrum, these errors are 0.9-1.25 of the real scatter.

For liquids, we compute the entropy using the two-phase thermodynamic model (2PT)~\cite{lin_two-phase_2003}. It splits the vDOS into a gas-like part, i.e. a hard-sphere fluid that carries the diffusion, and a solid-like part. For $N$ atoms of mass $m$ in the volume $V$, the normalized diffusivity $\Delta$ and the fluidicity $f$, the fraction of gas-like modes, are
\begin{equation}\label{eq:fluidicity}
\begin{gathered}
\Delta=\frac{2g(0)}{9N}\left(\frac{\pi k_BT}{m}\right)^{1/2}\left(\frac{N}{V}\right)^{1/3}\left(\frac{6}{\pi}\right)^{2/3},\\
2\Delta^{-9/2}f^{15/2}-6\Delta^{-3}f^5-\Delta^{-3/2}f^{7/2}+6\Delta^{-3/2}f^{5/2}+2f-2=0 ,
\end{gathered}
\end{equation}
with $g(0)$ per unit of frequency. The gas-like vDOS is a Lorentzian with the same value at zero frequency, which integrates to $3fN$ modes:
\begin{equation}\label{eq:ggas}
g_\mathrm{gas}(\nu)=\frac{g(0)}{1+\left[\dfrac{\pi g(0)\,\nu}{6fN}\right]^2} .
\end{equation}
The entropy is the sum of that of the hard-sphere fluid, with the equation of state of Carnahan and Starling~\cite{carnahan_equation_1969}, and of that of the solid-like part, which consists of quantum harmonic oscillators with the weight $W_S(\nu)$ of $S$ in Eq.~\ref{eq:harmonic}:
\begin{equation}\label{eq:s2pt}
\begin{aligned}
S_\mathrm{2PT}&=k_B\int\left[g(\nu)-g_\mathrm{gas}(\nu)\right]W_S(\nu)\,d\nu+\frac{S_\mathrm{HS}}{3}\int g_\mathrm{gas}(\nu)\,d\nu, \\
\frac{S_\mathrm{HS}}{k_B}&=\frac52+\ln\left[\left(\frac{2\pi mk_BT}{h^2}\right)^{3/2}\frac{V}{fN}\,z(y)\right]+\frac{y(3y-4)}{(1-y)^2},\\
z(y)&=\frac{1+y+y^2-y^3}{(1-y)^3},\qquad y=\frac{f^{5/2}}{\Delta^{3/2}} ,
\end{aligned}
\end{equation}
where $y$ is the packing fraction of the hard spheres. For a solid $g(0)=0$, hence $f=0$ and $S_\mathrm{2PT}$ is the harmonic entropy; for an ideal gas it tends to the Sackur-Tetrode entropy.

In a mixture, we treat each element as its own two-phase system, with its own $g_e$, $N_e$, and $m_e$, and we neglect the correlations between the velocities of different elements. Two volumes then enter the model. The first one is the volume $v_e$ of an atom of element $e$, which replaces $V/N$ in $\Delta$~\cite{lai_rapid_2012}. It sets the density of the hard-sphere fluid, and thus the fluidicity $f_e$ and the packing fraction $y_e$. The diameter of the hard spheres follows as $d_e=(6y_ev_e/\pi f_e)^{1/3}$: it is a result of the model, not an input. The second one is the volume in which the $f_eN_e$ gas-like atoms move, in $S_\mathrm{HS}$. For it we take the whole cell, so that $V/f_eN_e$ includes the ideal entropy of mixing of the gas-like atoms, while the solid-like atoms do not mix. As such, the mixture of ideal gases and the harmonic crystal remain the two limits of the model. Lai et al.~\cite{lai_rapid_2012} add instead the ideal entropy of mixing of all the atoms, $-k_B\sum_eN_e\ln(N_e/N)$.

By default, $v_e$ is the mean volume of the Voronoi cells of the atoms of element $e$, as proposed by Caro et al.~\cite{caro_accurate_2016} for molecular liquids. We build the cells with the periodic images of the atoms, on 40 snapshots spread evenly over the run. These volumes fill the simulation cell, they follow the structure of the fluid at the pressure and temperature of the run, and they exist for any element. In the pyrolite melt of Section~\ref{sec:example}, they range from 8.8~\AA$^3$ for Si to 24~\AA$^3$ for Na. The fluidicities lie between 0.26 (Si) and 0.46 (Fe), the hard-sphere diameters between 2.5 and 3.5~\AA, and the gas-like atoms bring 0.38~$k_B$/atom of entropy of mixing, out of 1.19 for all the atoms. The package offers four choices for this entropy of mixing: none, the gas-like atoms (the default), the cations among the cations and the anions among the anions, as in the Temkin model of ionic melts~\cite{temkin_mixtures_1945}, and all the atoms~\cite{lai_rapid_2012}. For the pyrolite melt they yield 9.99, 10.37, 10.50, and 11.18~$k_B$/atom, respectively. The mixing of all the atoms also counts exchanges between cations and anions, which charge ordering forbids in a silicate melt. A thermodynamic integration at the same pressure and temperature can tell which choice is right.

We tested three other definitions of $v_e$ on the same melt. First, the same volume $V/N$ for all the atoms, i.e. the one-fluid approximation~\cite{lai_rapid_2012}, yields the same entropy within 0.01~$k_B$/atom. In CaSiO$_3$ liquid, this approximation reproduces within 0.03~$k_B$/atom the entropy obtained with the partial molar volumes of the atoms~\cite{wilson_entropy_2021}. Second, hard spheres with ionic radii fail. We take half of the O-O distance as the radius of O, and the distance to O minus this radius for the cations. The first maxima of the pair distribution functions then yield radii of 1.37, 0.59, and 0.27~\AA\ for O, Mg, and Si, respectively, close to the tabulated ones~\cite{shannon_revised_1976}. However, scaled to fill the cell, these spheres leave only 0.17~\AA$^3$ to a Si atom. At such a density the fluidicity of Si becomes 0.47, close to that of Na (0.54), although Si diffuses five to six times slower. Moreover, in the hydrous andesite melt of our tests the same construction gives hydrogen a negative radius, $-0.38$~\AA. Finally, each element alone in the whole cell, $v_e=V/N_e$, as in the versions of the package up to 3.5.8, gives the single Na atom a hard sphere of 20~\AA\ in a cell of 13~\AA. The volumes or the radii of the atoms can also be given, for example from a Bader analysis.

\paragraph{Thermodynamic integration.} The \code{thermo\_integration\_umd.py} script computes the free energy and the entropy by integration from the ideal gas to the interacting system. It needs one run per coupling constant $\lambda$ (VASP \code{SCALEE}), in which the potential energy is $\lambda U$:
\begin{equation}\label{eq:ti}
F=F_\mathrm{ig}+\int_0^1\langle U\rangle_\lambda\,d\lambda,\qquad
F_\mathrm{ig}=-k_BT\sum_e\left[N_e\ln\frac{V}{\Lambda_e^3}-\ln N_e!\right],\qquad
\Lambda_e=\frac{h}{\sqrt{2\pi m_ek_BT}} ,
\end{equation}
where $\langle U\rangle_\lambda$ is the mean of the unscaled potential energy in the run at $\lambda$, and $F_\mathrm{ig}$ is the free energy of the ideal gas of the same atoms in the same cell. Because $\langle U\rangle_\lambda$ diverges as $\lambda\to0$, we take the integral over $x=2\lambda^{1-k}-1$ (default $k=0.8$)~\cite{dorner_melting_2018}:
\begin{equation}\label{eq:tix}
\int_0^1\langle U\rangle_\lambda\,d\lambda=\frac{1}{2(1-k)}\int_{-1}^{1}\langle U\rangle_{\lambda(x)}\,\lambda(x)^k\,dx,\qquad \lambda(x)=\left(\frac{x+1}{2}\right)^{1/(1-k)} ,
\end{equation}
whose integrand vanishes at $x=-1$. The Gauss-Legendre quadrature is used when the runs are at its nodes, and a cubic spline otherwise. With the weights $w_i$ of the quadrature and the errors $\sigma_i$ of the $\langle U\rangle_{\lambda_i}$ (Eq.~\ref{eq:tau}), the error of the integral is $[\sum_i(w_i\lambda_i^k\sigma_i)^2]^{1/2}/[2(1-k)]$. The entropy is $S=(E-F)/T$, with $E$ the mean internal energy of the run at $\lambda=1$, kinetic energy of the ions included. With exact $\langle U\rangle_\lambda$, the quadrature error is 0.47, 0.018, and 0.009~eV for 4, 8, and 10 nodes, respectively. Consequently, we advise using at least 8 nodes.

\section{Validation}\label{sec:validation}

We validate the package with a reusable suite, which is found in the \code{validation/} folder. The \code{run\_validation.py} script runs every script except the QBox parser, with its main options, in a fresh folder. For each case, it records key numbers (read by independent readers, not by the package) and the checksum of every output, and compares them with the committed references. The cases are:
\begin{itemize}
\item the parsing of VASP, ABINIT, LAMMPS, CP2K, and CASTEP outputs;
\item the orientations of molecules, the compositional fluctuations, and the exchange between phases on real runs (ice VII, a pyrolite melt with hydrogen);
\item the whole workflow on glycine, a pyrolite melt, ZnS, hexagonal corundum, and a hydrous andesite melt;
\item the parsing followed by the workflow;
\item the main options of each script;
\item small and odd files;
\item rerunning the workflow;
\item scripts stopped by a wrong option after a complete run, whose former outputs must remain;
\item synthetic runs with exact answers (Table~\ref{tab:synthetic}).
\end{itemize}
The suite reports any change in output, a number out of tolerance, a crash, or any change to the input data folder. The 71 cases, 33 of them synthetic, run in 13 minutes on a 16-core laptop; two more, on the largest runs, are optional. At every change of the code, the C libraries are compiled and the synthetic cases are run on Linux, Windows, and macOS. Statistical results are allowed eight times their error when it comes from five blocks. Over eight random-walk seeds, the normalized deviations had an rms of 1.16-1.35, with 3-4\% beyond 3, as expected.

\begingroup\small
\begin{longtable}{L{6.2cm}L{3.0cm}L{4.2cm}}
\caption{Synthetic tests of the validation suite: exact values and results of MAGMATOMIX/UMD (errors are one standard error).}\label{tab:synthetic}\\
\toprule
Test & Exact & Result \\
\midrule
\endfirsthead
\toprule
Test & Exact & Result \\
\midrule
\endhead
\bottomrule
\endfoot
Ideal gas, triclinic cell deformed at every snapshot: mean $g(r)$ beyond 2~\AA & 1 & 0.995-1.002 \\
fcc Cu, cubic and 60$^\circ$ primitive cells: coordination, first maximum & 12, 2.556~\AA & 12, 2.554 and 2.560~\AA \\
Rigid H$_2$O across the faces of a triclinic cell: H$_2$O fraction, H-O-H & 1, 104.52$^\circ$ & 1, 104.52$^\circ$ \\
Random walks: $D$ of Ar, Kr ($10^{-9}$ m$^2$/s) & 10, 2 & $10.11\pm0.26$, $2.01\pm0.05$ \\
Anisotropic random walk: principal $D$ ($10^{-9}$ m$^2$/s) & 2, 1, 0.5 & 2.27, 0.89, 0.50; directions within 2$^\circ$ \\
Ornstein-Uhlenbeck velocities: $D$ of Ar from VACF, MSD ($10^{-9}$ m$^2$/s) & 8.33 & $8.05\pm0.64$, $8.83\pm0.69$ \\
Harmonic oscillators: vDOS peaks (cm$^{-1}$) & 500, 1100 & 500.5, 1101.0 \\
Harmonic oscillators at 300~K: Einstein ZPE, $S$ of Si (meV, $k_B$) & 92.99, 1.005 & 92.94, 1.010 \\
Si and O on the sites of the fluorite structure, cell of 10~\AA: volumes of the Voronoi cells (\AA$^3$) & 8.789, 11.230 & 8.789, 11.230 \\
The same, ideal mixing of all the atoms: entropy of mixing of Si, O ($k_B$/atom) & 1.0986, 0.4055 & 1.0986, 0.4055 \\
The same, SiO$_8$ and OSi$_4$ units sharing their atoms: volume of a unit (\AA$^3$) & 31.25, 15.625 & 31.25, 15.625 \\
Ornstein-Uhlenbeck stresses: $\eta$ (mPa\,s) & 6.88 & $6.44\pm0.36$ \\
AR(1) series: error of the mean $T$, $P$ / exact & 1 & 1.05, 0.99 \\
Harmonic wells, 10 Gauss-Legendre $\lambda$: $F$ (eV/cell), $S$ ($k_B$/atom) & $-5.443$, 8.076 & $-5.447\pm0.019$, $8.087\pm0.023$ \\
Injected faults: duplicated snapshot, missed cell crossing & 2 warnings & 2 warnings \\
Rigid H$_2$O pairs head-to-tail at 3.0~\AA\ and antiparallel at 3.6~\AA: $\langle\cos\theta\rangle$, dipolar factor & 1, 2; $-1$, 1 & 1, 2; $-1$, 1 \\
CH$_4$ pairs, same and inverted orientations: $K_3$ & 1, $-1$ & 1.000, $-1.000$ \\
Rigid H$_2$O, CH$_4$, OH rotors: symmetry numbers & 2, 12, 1 & 2, 12, 1 \\
Ideal mixing, segregated halves: variance of the counts/binomial & 1, 2 & 0.98-1.03, 2.00 \\
Random Fe-Ni alloy: concentration-fluctuation ratio, fraction of sub-cells with 1.5$\times$ the Ni & 1, 0.0964 & 0.997, 0.0963 \\
He between an Ar slab and its gas: interface area (nm$^2$), gas volume fraction, gas $T$ (K), partition coefficient & 8, 0.5, 1000, 2 & 8.004, 0.4999, 1000.4, 2.07 \\
H$_2$ and He gas over an Ar slab: van der Waals pressure of every snapshot & exact & within $3\times10^{-6}$ \\
He between an Fe slab and a Si-O slab of the same density: exchange rates (ps$^{-1}$), partition coefficient & 20, 60; 3 & $19.3\pm0.7$, $59.9\pm2.0$; $3.09\pm0.13$ \\
SiO$_4$ and Si$_2$O$_7$ turning, drifting and vibrating in a deforming triclinic cell: MSRD and static $\sigma^2$ (165 values) & brute force & equal within $3\times10^{-9}$ \\
H in the bonds of diamond with an N, in the voids of fcc Pd, and on the O of MgO with an Al, the crystals drifting in a changing cell: jumps; escapes from N and Al; fraction of the time in these traps & 61, 45, 51; 5, 6; 0.863, 0.190 & 61, 45, 51; 5, 6; 0.863, 0.190 \\
CASTEP trajectory files, ABINIT history files, and an OUTCAR of VASP written for the tests (triclinic cell changing at every frame, a continued run, isotopes, a last frame cut short; three elements in mixed order, velocities in the next record or in their own; three runs in one file, positions printed twice): every value of the UMD files & as written & equal within the rounding of the UMD files \\
\end{longtable}
\endgroup

\section{Performance}\label{sec:performance}

\begin{table}[!htbp]
\centering\small
\caption{Wall times on an Apple M4 Max with 128 GB of RAM (16 cores, macOS, Python 3.14). Hydrous andesite: 216 atoms, 16\,132 snapshots, 447 MB; ZnS: 216 atoms, 10\,000 snapshots. The workflow of version 3.5 also runs the compositional fluctuations, and leaves the polymerization and the diffusion of the chemical species, which version 2.12 ran, to the user (9~s and 5~s more for these two runs). Repeated timings vary by about 20\% from day to day. The times are those of version 3.5; version 3.5.4, timed next to it on the same day, runs as fast within this variation (the two workflows in 44~s and 29~s) and writes identical outputs. In the workflow, version 3.5.6 changes only the errors of the vDOS and of the harmonic thermodynamics.}
\label{tab:timing}
\begin{tabular}{lrr}
\toprule
Task & before & UMD 3.5 \\
\midrule
Whole workflow, hydrous andesite (v2.12 $\to$ 3.5) & 309 s & 42 s \\
Whole workflow, ZnS (v2.13 $\to$ 3.5) & 50 s & 27 s \\
Speciation with angles and bond lifetimes, ZnS (v2.12 $\to$ 3.5) & 72 s & 6.4 s \\
Bonds, hydrous andesite: time, memory & 8.8 s, 770 MB & 1.6 s, 70 MB \\
$g(r)$, hydrous andesite: time, memory & 1.65 s, 307 MB & 1.0 s, 61 MB \\
Full thermodynamics (\code{averages.py -a}), hydrous andesite & 10.3 s & 2.7 s \\
Reading the positions, hydrous andesite & 2.7 s & 0.7 s \\
MSD (former C code against FFT), CPU time & $\sim$100$\times$ & 1$\times$ \\
\bottomrule
\end{tabular}
\end{table}

The parsing of numbers and the inner loops over atom pairs are in C, loaded through \code{ctypes}: a reader of UMD files that builds an index of the byte offset of every snapshot, the bond search in sub-cells, the pair histograms, and the cluster search. We parallelize the analysis over the snapshots. The worker processes receive them in batches of at most 64~MB of input (one snapshot when it is larger), with at least four tasks per worker. Each worker reads its own snapshots from the file. At most two batches per worker are queued, and the results are written in order as they arrive. Consequently, the memory used is a few batches, whatever the length of the run. We use processes rather than threads, because on macOS the C reader in threads spent most of its time on a system lock. Transport and spectra use the FFTs of NumPy~\cite{harris_array_2020} and SciPy~\cite{virtanen_scipy_2020}. Table~\ref{tab:timing} gives the times for the reference runs; all outputs are identical before and after each change, or the differences are explained.

\section{Corrections to former versions}\label{sec:corrections}

Rewriting and testing the scripts one by one revealed a series of bugs in the former versions. Most of them were in the parsers and in the treatment of non-orthogonal or changing cells, like the crossings of the cell faces missed by the VASP parser, which produced a fake diffusion in solids, or the $g(r)$ normalized by the cube of the longest lattice vector instead of the volume. Others changed the results on melts directly. The MSD was fitted within the cage regime, which yielded diffusion coefficients that were 30-90\% too high, depending on the run length, and the mean errors ignored the correlations, making them 3-10 times too small. In the two-phase model, each element of a mixture was taken alone in the whole cell, which gave the pyrolite melt an entropy of 9.94 instead of 10.37~$k_B$/atom. The former UMD files remain readable, and \code{repair\_umd.py} recomputes the velocities and the unwrapped positions of the files written by the faulty parsers. The full list, with the effect of each bug on a test run, is in the changelog of the repository.

\section{Example: a pyrolite melt}\label{sec:example}

\begin{figure}[!htbp]
\centering
\includegraphics[width=\textwidth]{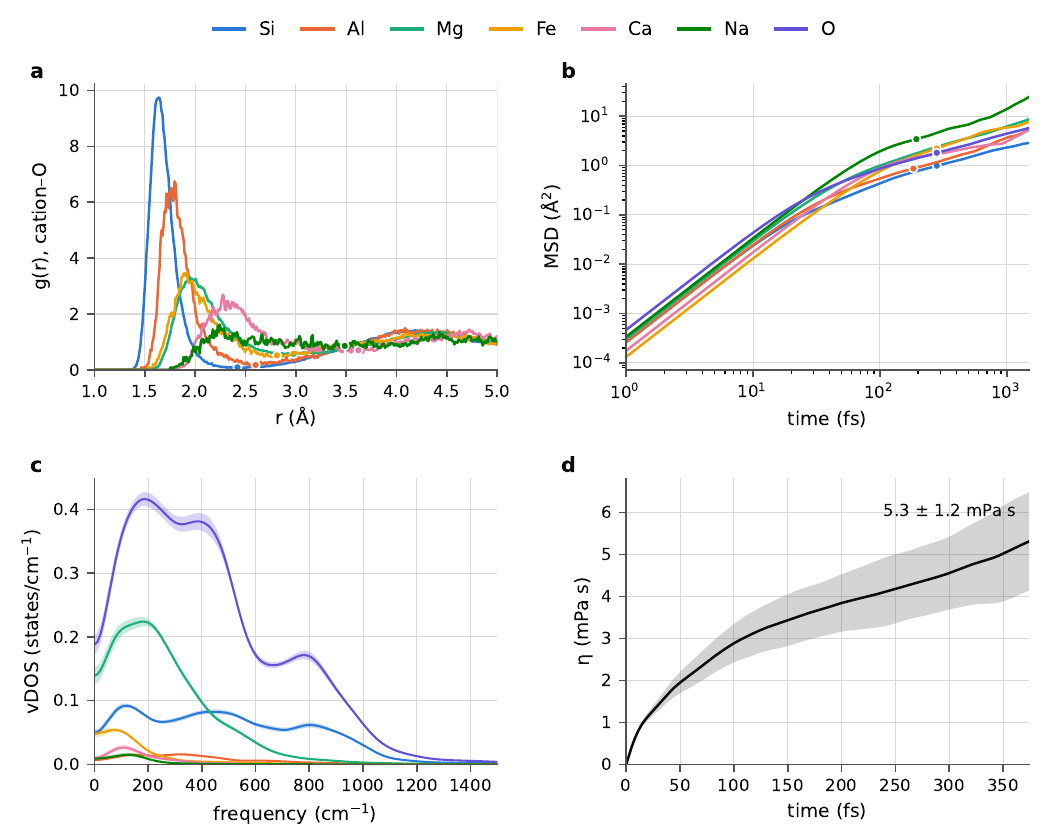}
\caption{Pyrolite melt at 3000~K, results of \code{umd\_workflow.py}. (a) Cation-O pair-distribution functions; dots mark the first minima, used as bond cutoffs. (b) Mean square displacements; dots mark the start of the fit of $D$. (c) Vibrational densities of states with their error bands. (d) Running Green-Kubo viscosity with its error from four blocks.}
\label{fig:pyrolite}
\end{figure}

\begin{sloppypar}
As in the 2021 paper, we analyze a pyrolite melt~\cite{caracas_meltcrystal_2019}: 153 atoms (Na$_1$Ca$_2$Fe$_4$Mg$_{30}$Al$_3$Si$_{24}$O$_{89}$), obtained from an {\em ab initio} molecular dynamics simulation with VASP. The trajectory has 3000 snapshots of 1~fs at 3000~K, in a cubic cell of 2197~\AA$^3$ (2.445~g/cm$^3$). The whole analysis is one command, \code{umd\_workflow.py -f pyrolite.a13.T3000K.outcar.umd.dat}, and takes 14~s. Figure~\ref{fig:pyrolite} and Table~\ref{tab:pyrolite} show the main results.
\end{sloppypar}

The quality check flags an energy drift with 22 jumps of the conserved energy, caused by electronic steps that did not converge. We obtain a mean pressure of $1.35\pm0.16$~GPa, a temperature of $3000\pm14$~K, and $C_V=3.73\pm0.24\,Nk_B$. At these conditions, Si and Al are fourfold coordinated, while Mg is fivefold coordinated on average. We discussed the changes of these coordinations with pressure in this melt in a previous study~\cite{solomatova_pressureinduced_2019}. The most frequent species are SiO$_4$ (34\% of the species time), MgO$_5$ (19\%), MgO$_4$ (14\%), and MgO$_6$ (10\%). The diffusion coefficients range from $3\times10^{-9}$ (Si and Ca) to $2\times10^{-8}$~m$^2$/s (Na).

However, the run is short; its purpose is simply to validate and exemplify the scripts, and the package flags it. For Si, Mg, Fe, Ca, and O, the slope of the MSD still decreases at the end of the usable lags: the run is too short for their linear regime, and their coefficients, fitted between 281 and 1124~fs, are upper bounds. Over these windows the MSD is close to linear, with $\alpha$ of 0.99-1.06, except for Fe (1.16). The errors come from 2 to 4 blocks, the most that reach each window; they range from 17\% (Mg) to 84\% (Ca), and exceed $D$ for Fe. Moreover, the Na and Ca coefficients are obtained from 1 and 2 atoms, respectively. The running viscosity is still rising at the end of the integral; thus, the value of $5.3\pm1.2$~mPa\,s is a lower bound. The vDOS is non-zero at zero frequency, which is the signature of a liquid. Consequently, the harmonic entropy is not meaningful, and the two-phase entropy, $10.37\,k_B$/atom, is the one to use. Longer runs, or several runs at the same conditions, would be needed to obtain the transport properties at the 10\% level.

\begin{table}[!htbp]
\centering\small
\caption{Pyrolite melt at 3000~K: first maximum $r_\mathrm{max}$ and minimum $r_\mathrm{min}$ of the cation-O $g(r)$, coordination number CN, self-diffusion coefficient $D$ with its error, and exponent $\alpha$ of $\mathrm{MSD}-c$ over the fit window. The $D$ of Si, Mg, Fe, Ca, and O are upper bounds.}
\label{tab:pyrolite}
\begin{tabular}{lccccc}
\toprule
 & $r_\mathrm{max}$ (\AA) & $r_\mathrm{min}$ (\AA) & CN & $D$ ($10^{-9}$ m$^2$/s) & $\alpha$ \\
\midrule
Si & 1.632 & 2.420 & 4.00 & $2.9\pm0.7$ & 1.06 \\
Al & 1.761 & 2.600 & 4.09 & $5.2\pm4.1$ & 0.99 \\
Mg & 1.957 & 2.979 & 4.93 & $8.6\pm1.4$ & 0.99 \\
Fe & 1.902 & 2.812 & 4.14 & $7.9\pm12.2$ & 1.16 \\
Ca & 2.339 & 3.621 & 7.72 & $3.1\pm2.6$ & 1.02 \\
Na & 2.252 & 3.485 & 5.90 & $18\pm13$ & 1.02 \\
O  & -- & -- & -- & $5.9\pm2.1$ & 1.03 \\
\bottomrule
\end{tabular}
\end{table}

\section{Outlook}\label{sec:outlook}

However, the main aim of the next versions is size. Machine-learning potentials now bring the accuracy of {\em ab initio} forces to classical runs of millions to billions of atoms, i.e. to nucleation, phase separation, and interfaces at the scale of tens of nanometers. We aim at analyzing such runs with MAGMATOMIX/UMD up to $10^9$ atoms, on a workstation for $10^7$-$10^8$ atoms and on a cluster node beyond.

Part of the package already scales with the number of atoms. The workers read their own snapshots from byte offsets in the file, the batches are sized by their bytes, and the memory of the bond search and of the pair-distribution functions does not grow with the length of the run. The bonds are found with sub-cells, in a time linear in the number of atoms. But at $10^9$ atoms one line per atom of about 130 bytes makes a snapshot of about 130~GB of text, more than the memory of a workstation, and a run of 1000 snapshots of 130~TB. Moreover, the pair-distribution functions still compare all the pairs of atoms, the clusters are found by recursion, one call deeper per atom of a network, the counts of the C libraries are 32-bit integers, which overflow at about $5\times10^8$ atoms, and the MSD and the vDOS read the whole trajectory into memory. As such, we plan one release per step, each checked against the validation suite:
\begin{itemize}
\item version 3.6 measures the time and the memory of every script on synthetic runs of $10^5$ to $10^7$ atoms, and removes the hard limits: 64-bit counts and clusters found by union-find, nearly linear in the number of bonds;
\item version 3.7 makes every analysis of a snapshot linear in the number of atoms, with the pair-distribution functions computed on neighbor cells, as the bonds are;
\item version 3.8 bounds the memory by a budget: the species are written as their lives end, and the MSD and the vDOS are computed by chunks of atoms, or on a random sample of them, which is enough for the diffusion coefficients;
\item version 3.9 adds a binary file type next to the UMD text format, which stays unchanged: the atoms in fixed-width columns read by memory mapping, an index of the snapshots, and a copy ordered by atom for the MSD and the vDOS;
\item version 3.10 splits a snapshot among the workers by regions of the cell, with a margin of the bond cutoff, and joins the clusters across the borders by union-find.
\end{itemize}
\begin{sloppypar}
Eventually, version 4.0 will run on GPUs and on several nodes. New parsers (Quantum ESPRESSO, current QBox, Abacus, etc.) will come as minor releases. 
\end{sloppypar}

\section{Conclusions}\label{sec:conclusions}

We present version 3 of MAGMATOMIX/UMD, a Python package for the analysis of molecular-dynamics simulations of melts and fluids. One plain-text file holds the trajectory and the thermodynamic conditions of a run; consequently, the same scripts analyze the simulations done with VASP, ABINIT, CASTEP, CP2K, and LAMMPS. We obtain the structure, the chemical species and their lifetimes, the transport and the thermodynamic properties, as well as the exchange of atoms between phases and the jumps of interstitial atoms in solids, in cells of any shape. The whole analysis of a typical ab initio run takes less than one minute on a 16-core laptop.

We calibrate the errors of the statistical results on synthetic data. These errors show which properties a given run can yield. For the pyrolite melt, a run of 3~ps yields the coordination numbers and the dominant chemical species, but only a lower bound of the viscosity, and upper bounds of the diffusion coefficients of most elements. Finally, we advise the users of former versions to check their results against the corrections listed in the changelog. The former UMD files remain readable, and \code{repair\_umd.py} recomputes the velocities and the unwrapped positions in those written by the faulty parsers; thus, former simulations can be analyzed again.

\section*{Code availability}
MAGMATOMIX/UMD is distributed under the GNU GPL v3 and CeCILL v2 licenses at \url{https://github.com/rcaracas/MAGMATOMIX-UMD_package} (release 3.5.10). The validation suite and the script that makes Figure~\ref{fig:pyrolite} are part of the repository. It runs on Linux, macOS, and Windows and requires Python 3, NumPy, SciPy, and Matplotlib; the C libraries are compiled with any C compiler or taken as precompiled from the release.

\section*{Acknowledgments}
We acknowledge support from the European Research Council (Advanced ERC grant DAWN no. 101198636 and Consolidator ERC grant IMPACT no. 681818),  the HERMES IdEx program (grant VOLCANOR of ANR-18-IDEX-0001) implemented by Universit\'e Paris Cit\'e, and the CNES aiPSY grant (APR 11283). Simulations were performed and tested on the CINES, CCRT, and IDRIS machines under grant 06368 to RC. We thank the former contributors A. Kobsch, N. Solomatova, and Z. Li. Claude Code (Anthropic; models Opus 5.5 and Fable 5.2) assisted the rewriting and testing of the code.

\bibliographystyle{unsrtnat}
\bibliography{refs}

\end{document}